\documentclass[conference]{IEEEtran}
\IEEEoverridecommandlockouts

\usepackage{cite}
\usepackage{amsmath,amssymb,amsfonts}
\usepackage{graphicx}
\usepackage{xcolor}
\usepackage{booktabs}
\usepackage{multirow}
\usepackage{array}
\usepackage{textcomp}
\usepackage{url}
\usepackage{balance}
\usepackage{flushend}
\usepackage{comment}
\usepackage{booktabs}
\usepackage{array}

\usepackage[ruled,vlined,linesnumbered]{algorithm2e}
\SetAlgoNlRelativeSize{-1}
\DontPrintSemicolon

\def\BibTeX{{\rm B\kern-.05em{\sc i\kern-.025em b}\kern-.08em
    T\kern-.1667em\lower.7ex\hbox{E}\kern-.125emX}}

\usepackage[caption=false,font=footnotesize]{subfig}

\begin{document}

\title{TinyCAN-LLM: A Lightweight Language Model Framework for CAN Bus Intrusion Detection in Internet of Vehicles}

\author{
\IEEEauthorblockN{Abdelaziz Amara Korba\textsuperscript{*}, Raja Wasseem Anwar}
\IEEEauthorblockA{\textit{Department of Computer Science, German University of Technology in Oman}\\
Muscat, Oman\\
Email:abdelaziz.amarakorba@gutech.edu.om, raja.anwar@gutech.edu.om}
\thanks{\textsuperscript{*}Corresponding author: Abdelaziz Amara Korba. Email: abdelaziz.amarakorba@gutech.edu.om}
}

\maketitle

\begin{abstract}
The Internet of Vehicles (IoV) relies on secure in-vehicle and vehicle-to-infrastructure communication to support connected vehicular services. However, the Controller Area Network (CAN) bus remains vulnerable to cyberattacks that can compromise the reliability of vehicular operations. Although conventional machine learning models have been widely used for CAN bus intrusion detection, most existing approaches process CAN records as independent numerical samples, limiting their ability to explicitly model contextual dependencies among consecutive messages and to support interpretable security alerts. To address this gap, this paper proposes TinyCAN-LLM, a lightweight language-model-assisted intrusion detection framework for CAN bus security in IoV-enabled vehicular environments. The key idea is to represent CAN identifiers and data bytes as compact structured token sequences, allowing a tiny language model to learn contextual byte-level and message-level patterns through sliding windows of consecutive CAN messages. The proposed framework fine-tunes a Qwen2.5-0.5B-based tiny language model using 4-bit quantization and LoRA adaptation, with only 0.173\% of the parameters being trainable. Experiments are conducted on the CICIoV2024 dataset, covering one benign class and five attack-specific classes. The results show that TinyCAN-LLM achieves 99.80\% accuracy, 99.80\% macro F1-score, and a macro false positive rate of 0.04\%. These findings demonstrate that CAN traffic can be effectively modeled as structured token sequences, providing a lightweight and context-aware foundation for intrusion detection in IoV environments.
\end{abstract}


\section{Introduction}
The Internet of Vehicles (IoV) is a key component of modern vehicular ecosystems, enabling vehicles, roadside units, edge servers, and cloud platforms to cooperate in support of mobility, traffic management, and safety-related services. While external vehicular communications, such as vehicle-to-vehicle and vehicle-to-infrastructure links, have received significant attention~\cite{korba2023federated, amara2024zero, korba2024life}, the security of intra-vehicle communication remains equally critical. A compromised in-vehicle network may affect sensor readings, actuator commands, and vehicle-state information that can subsequently influence higher-level IoV services~\cite{lampe2024can}.

The Controller Area Network (CAN) bus is widely used to interconnect electronic control units (ECUs) inside vehicles. Although CAN is efficient and robust for real-time vehicular communication, it was not originally designed with strong authentication, confidentiality, or message-integrity mechanisms~\cite{ciciov2024}. Consequently, CAN networks remain vulnerable to attacks that can manipulate, replay, or disrupt in-vehicle messages. In IoV environments, such attacks are particularly concerning because abnormal in-vehicle signals may affect not only local vehicle behavior but also connected vehicular services.

Machine learning (ML) has been widely adopted for CAN bus intrusion detection~\cite{lampe2024can,rahal2022antibotv}. However, many ML-based approaches~\cite{rajapaksha2023ai} process CAN records as independent tabular samples. This formulation can be effective in several settings, but it does not fully exploit the sequential nature of CAN communication, where malicious behavior may emerge through repeated identifiers, abnormal byte transitions, or inconsistent patterns across consecutive messages. Moreover, conventional classifiers~\cite{rajapaksha2023ai, korba2025mitigating} typically provide a class decision without an alert-oriented explanation that can be interpreted by an operator or an edge monitoring system.

Recent advances in large language models (LLMs) have demonstrated the potential of language-model-based methods in cybersecurity tasks such as intrusion detection and prediction~\cite{diaf2024bartpredict, diaf2024beyond}, phishing detection~\cite{al2026user}, incident response~\cite{tellache2025advancing}, and security analysis~\cite{al2026llm}. Their relevance in this context stems from their ability to model symbolic sequences, capture contextual dependencies, and support human-readable explanations. These properties are also relevant to CAN bus security, since CAN traffic follows a structured and sequential format in which identifiers and data bytes can be viewed as ordered symbolic elements.

Motivated by this observation, this paper introduces \textit{TinyCAN-LLM}, a lightweight Qwen-based language model framework for CAN bus intrusion detection in IoV environments. TinyCAN-LLM reformulates CAN traffic as compact structured token sequences and applies a sliding-window mechanism to preserve short-term temporal context across consecutive messages. This representation enables the model to capture byte-level variations, message-level dependencies, and local contextual behaviors that may characterize abnormal CAN activity. In addition, the language-model formulation supports concise alert-oriented explanations, making the detection output more interpretable for vehicular security monitoring. The main contributions of this paper are summarized as follows:
\begin{itemize}
    \item We propose \textit{TinyCAN-LLM}, a lightweight Qwen-based language model framework for CAN bus intrusion detection in IoV environments, where CAN traffic is modeled as structured token sequences instead of isolated tabular records.

    \item We introduce a CAN-to-token representation combined with a sliding-window mechanism to encode CAN identifiers and data bytes while preserving the temporal context of consecutive messages.

    \item We evaluate TinyCAN-LLM on the CICIoV2024 dataset under a six-class classification setting and analyze its detection performance, false positive behavior, inference latency, confidence distribution, alert explanations, and limitations related to repeated CAN messages.
\end{itemize}

The remainder of this paper is organized as follows. Section~\ref{sec:related_work} reviews related work. Section~\ref{sec:proposed_solution} presents the proposed TinyCAN-LLM framework. Section~\ref{sec:performance_evaluation} reports the experimental validation and performance evaluation results. Finally, Section~\ref{sec:conclusion} concludes the paper.

\section{Related Work}
\label{sec:related_work}

CAN bus intrusion detection has received significant attention due to the absence of native authentication, authorization, and confidentiality mechanisms in legacy in-vehicle networks. Rajapaksha et al.~\cite{rajapaksha2023ai} provide a comprehensive review of AI-based intrusion detection systems for in-vehicle networks, highlighting the diversity of attack types, CAN-frame features, learning algorithms, datasets, and evaluation protocols. Their survey also emphasizes that CAN intrusion detection must consider the specific structure of in-vehicle traffic and the resource constraints of vehicular deployment.

Several studies have investigated sequence-aware models for CAN bus security. Hossain et al.~\cite{9216166} proposed an LSTM-based intrusion detection system for in-vehicle CAN communications, showing that recurrent neural networks can capture temporal dependencies in CAN traffic and achieve high detection accuracy. Similarly, Ma et al.~\cite{ma2022gru} introduced a lightweight GRU-based IDS designed for real-time deployment on in-vehicle embedded devices. These works demonstrate the relevance of temporal modeling for CAN intrusion detection, especially when malicious behaviors appear through message sequences rather than isolated frames.

The availability of realistic datasets is another important factor for evaluating automotive IDSs. Lampe and Meng~\cite{lampe2024can} introduced \textit{can-train-and-test}, a curated CAN dataset collected from multiple vehicles and manufacturers, with attack scenarios designed to assess generalization across vehicles and unseen attacks. Neto et al.~\cite{ciciov2024} proposed CICIoV2024, a realistic IoV CAN bus dataset generated from experiments on the intact internal structure of a 2019 Ford vehicle equipped with real ECUs. By considering realistic intra-vehicle communication and ECU interactions, CICIoV2024 provides a relevant benchmark for evaluating IDS solutions in IoV environments.

Other works have explored alternative representations to improve robustness and interpretability. Park et al.~\cite{10105249} proposed G-IDCS, a graph-based intrusion detection and classification system for the CAN protocol. Their approach combines graph features, threshold-based detection, and machine learning-based attack classification, while also providing feature-level explanations for detection decisions. More recently, Quintano et al.~\cite{quintano2025pa} proposed PA-JJAMA, an LLM-based CAN intrusion detection system that fine-tunes language models such as SecureBERT, LLaMA-2, and LLaMA-3 for attack classification and explanation generation. This work highlights the potential of LLMs to support both detection and interpretable reasoning in CAN bus security.

Compared with these studies, the present work focuses on a lightweight Qwen2.5-0.5B-based formulation for CAN bus intrusion detection in IoV environments. TinyCAN-LLM represents CAN identifiers and data bytes as structured token sequences and uses a sliding-window mechanism to preserve short-term temporal context. Unlike recurrent models that operate on numerical sequences, graph-based approaches that rely on graph features, or larger LLM-based solutions, TinyCAN-LLM combines compact CAN-to-token encoding, 4-bit quantization, LoRA adaptation, and alert-oriented explanations to support gateway-level intrusion detection with reduced trainable-parameter overhead.

\section{Proposed Solution}
\label{sec:proposed_solution}

This section presents \textit{TinyCAN-LLM}, a lightweight Qwen-based language model framework for CAN bus intrusion detection in IoV environments. The proposed approach reformulates CAN traffic analysis as a structured sequence modeling problem. Instead of processing each CAN record as an isolated numerical vector, consecutive CAN messages are converted into compact token sequences and analyzed using a Qwen2.5-0.5B-based tiny language model. This allows the model to capture byte-level patterns, message-level dependencies, and short-range temporal behaviors that may characterize abnormal CAN activity.

\subsection{CAN Message Modeling and Token-Based Representation}
\label{subsec:can_token_representation}

Let a CAN message observed at time step $t$ be denoted as
\begin{equation}
    \mathbf{x}_{t} = \left(id_t, d_{t,0}, d_{t,1}, \ldots, d_{t,7}\right),
\end{equation}
where $id_t$ is the CAN identifier and $d_{t,j}$ denotes the $j$-th data byte, with $j \in \{0,\ldots,7\}$. A conventional tabular intrusion detection model usually learns a mapping
\begin{equation}
    f: \mathbf{x}_{t} \rightarrow y_t,
\end{equation}
where $y_t$ is the class label associated with the current message. Although efficient, this formulation does not explicitly exploit the sequential nature of CAN traffic, where abnormal behaviors may appear through repeated identifiers, unusual byte transitions, or correlated patterns across consecutive messages.

To incorporate local temporal context, TinyCAN-LLM constructs a sliding window of length $w$:
\begin{equation}
    \mathbf{W}_{t} =
    \left[
    \mathbf{x}_{t-w+1},
    \mathbf{x}_{t-w+2},
    \ldots,
    \mathbf{x}_{t}
    \right].
\end{equation}
Each message is converted into a structured token representation using an encoding function $\phi(\cdot)$:
\begin{equation}
    \phi(\mathbf{x}_{t}) =
    \texttt{ID=}id_t \; \Vert \;
    \texttt{DATA=} [d_{t,0}, d_{t,1}, \ldots, d_{t,7}],
\end{equation}
where $\Vert$ denotes concatenation. The complete token sequence for a CAN window is then defined as
\begin{equation}
    \mathbf{s}_{t} =
    \phi(\mathbf{x}_{t-w+1}) \Vert
    \phi(\mathbf{x}_{t-w+2}) \Vert
    \cdots \Vert
    \phi(\mathbf{x}_{t}).
\end{equation}
Thus, each input sample is represented as a structured CAN-token sequence that preserves both the internal organization of each CAN frame and the temporal order of consecutive messages.

\subsection{Qwen-Based Contextual Encoding and Classification}
\label{subsec:qwen_classification}

The structured sequence $\mathbf{s}_{t}$ is tokenized and passed to the Qwen-based language model. Let $\mathcal{T}(\cdot)$ denote the tokenizer and
\begin{equation}
    \mathbf{z}_{t} = \mathcal{T}(\mathbf{s}_{t})
\end{equation}
be the resulting token sequence. The Qwen2.5-0.5B backbone, parameterized by $\theta$, produces contextual hidden representations:
\begin{equation}
    \mathbf{H}_{t} = \mathrm{Qwen}_{\theta}(\mathbf{z}_{t}).
\end{equation}
A pooled representation $\mathbf{h}_{t}$ is extracted from the hidden states:
\begin{equation}
    \mathbf{h}_{t} = \mathrm{Pool}(\mathbf{H}_{t}).
\end{equation}
This embedding summarizes the contextual behavior of the CAN window and is forwarded to a lightweight classification head.

The classification layer estimates the posterior probability over the class set $\mathcal{Y}=\{1,\ldots,C\}$ as
\begin{equation}
    \hat{\mathbf{p}}_{t}
    =
    \mathrm{softmax}
    \left(
    \mathbf{W}_{c}\mathbf{h}_{t}+\mathbf{b}_{c}
    \right),
\end{equation}
where $\mathbf{W}_{c}$ and $\mathbf{b}_{c}$ are the trainable parameters of the classifier. The predicted label is obtained by
\begin{equation}
    \hat{y}_{t} = \arg\max_{c \in \mathcal{Y}} \hat{p}_{t,c}.
\end{equation}
The model is optimized using the categorical cross-entropy loss:
\begin{equation}
    \mathcal{L}
    =
    - \frac{1}{N}
    \sum_{i=1}^{N}
    \sum_{c=1}^{C}
    \mathbb{I}(y_i=c)
    \log(\hat{p}_{i,c}),
\end{equation}
where $N$ is the number of training samples, $y_i$ is the true label, $\hat{p}_{i,c}$ is the predicted probability for class $c$, and $\mathbb{I}(\cdot)$ is the indicator function.

The role of the Qwen-based language model is not to act as a general-purpose conversational model, but as a compact contextual encoder for structured CAN-token sequences. By processing a window of consecutive messages, the model learns relationships between identifiers, byte values, and their local temporal organization.

\subsection{Efficient Workflow and Deployment}
\label{subsec:workflow_alerting}

To make TinyCAN-LLM computationally feasible, the Qwen2.5-0.5B backbone is loaded using 4-bit quantization and adapted with Low-Rank Adaptation (LoRA). Instead of fully updating a dense weight matrix $\mathbf{W} \in \mathbb{R}^{m \times n}$, LoRA introduces a low-rank update:
\begin{equation}
    \mathbf{W}' = \mathbf{W} + \Delta \mathbf{W},
    \qquad
    \Delta \mathbf{W} = \mathbf{B}\mathbf{A},
\end{equation}
where $\mathbf{A} \in \mathbb{R}^{r \times n}$ and $\mathbf{B} \in \mathbb{R}^{m \times r}$ are trainable matrices, with $r \ll \min(m,n)$. This strategy preserves the contextual representation capability of the pre-trained Qwen model while reducing the trainable-parameter overhead. In our implementation, only $0.173\%$ of the model parameters are trainable.

Algorithm~\ref{alg:tinycan_llm} summarizes the complete TinyCAN-LLM workflow. CAN frames are grouped into sliding windows, converted into structured token sequences, and processed by the quantized Qwen backbone. During training, only the LoRA parameters and the classification head are updated. During inference, the model outputs the predicted class and a confidence score:
\begin{equation}
    \gamma_t = \max_{c \in \mathcal{Y}} \hat{p}_{t,c}.
\end{equation}
When suspicious behavior is detected, the predicted class, confidence score, and observed CAN-token pattern can be used to generate a concise alert explanation for operator-level interpretation.

\begin{algorithm}[!t]
\small
\caption{TinyCAN-LLM Workflow}
\label{alg:tinycan_llm}

\KwIn{
$\mathcal{D}=\{(\mathbf{x}_t,y_t)\}_{t=1}^{T}$, $w$, $\delta$, $\mathcal{T}$, $Q_{\theta}$, $r$, $E$, $\eta$
}
\KwOut{
$\mathcal{M}$, $\hat{y}$, $\gamma$
}

\vspace{0.2em}
$Q_{\theta} \leftarrow \mathrm{Quant}_{4\text{-bit}}(Q_{\theta})$\;
$\Delta \mathbf{W} \leftarrow \mathbf{B}\mathbf{A}$,
$\mathbf{A}\in\mathbb{R}^{r\times n}$,
$\mathbf{B}\in\mathbb{R}^{m\times r}$\;
$\theta_{\mathrm{tr}} \leftarrow \{\mathbf{A},\mathbf{B},\mathbf{W}_c,\mathbf{b}_c\}$\;
$\mathcal{S} \leftarrow \emptyset$\;

\vspace{0.2em}
$t \leftarrow w$\;
\While{$t \leq T$}{
    $\mathbf{W}_{t} \leftarrow [\mathbf{x}_{t-w+1},\ldots,\mathbf{x}_{t}]$\;
    $\mathbf{s}_{t} \leftarrow
    \phi(\mathbf{x}_{t-w+1}) \Vert \cdots \Vert \phi(\mathbf{x}_{t})$\;
    $\mathbf{z}_{t} \leftarrow \mathcal{T}(\mathbf{s}_{t})$\;
    $\mathcal{S} \leftarrow \mathcal{S} \cup \{(\mathbf{z}_{t},y_t)\}$\;
    $t \leftarrow t+\delta$\;
}

$(\mathcal{S}_{\mathrm{train}},\mathcal{S}_{\mathrm{test}})
\leftarrow \mathrm{Split}(\mathcal{S})$\;

\vspace{0.2em}
\For{$e \leftarrow 1$ \KwTo $E$}{
    \ForEach{$\mathcal{B} \subset \mathcal{S}_{\mathrm{train}}$}{
        $\mathbf{H} \leftarrow Q_{\theta}(\mathbf{z}_{\mathcal{B}})$\;
        $\mathbf{h} \leftarrow \mathrm{Pool}(\mathbf{H})$\;
        $\hat{\mathbf{p}} \leftarrow
        \mathrm{softmax}(\mathbf{W}_c\mathbf{h}+\mathbf{b}_c)$\;
        $\mathcal{L} \leftarrow
        -\frac{1}{|\mathcal{B}|}
        \sum_{i\in\mathcal{B}}
        \sum_{c=1}^{C}
        \mathbb{I}(y_i=c)\log(\hat{p}_{i,c})$\;
        $\theta_{\mathrm{tr}} \leftarrow
        \theta_{\mathrm{tr}}-\eta\nabla_{\theta_{\mathrm{tr}}}\mathcal{L}$\;
    }
}

\vspace{0.2em}
\ForEach{$(\mathbf{z}_{t},y_t)\in\mathcal{S}_{\mathrm{test}}$}{
    $\mathbf{H}_{t} \leftarrow Q_{\theta}(\mathbf{z}_{t})$\;
    $\mathbf{h}_{t} \leftarrow \mathrm{Pool}(\mathbf{H}_{t})$\;
    $\hat{\mathbf{p}}_{t} \leftarrow
    \mathrm{softmax}(\mathbf{W}_c\mathbf{h}_{t}+\mathbf{b}_c)$\;
    $\hat{y}_{t} \leftarrow
    \arg\max_{c\in\mathcal{Y}}\hat{p}_{t,c}$\;
    $\gamma_t \leftarrow
    \max_{c\in\mathcal{Y}}\hat{p}_{t,c}$\;
}

\vspace{0.2em}
\Return{$\mathcal{M}=(Q_{\theta},\mathbf{A},\mathbf{B},\mathbf{W}_c,\mathbf{b}_c),\hat{y},\gamma$}\;

\end{algorithm}

From a deployment perspective, TinyCAN-LLM is designed as a passive monitoring module for an in-vehicle CAN security gateway, telematics control unit, or automotive edge unit. This placement allows the system to observe CAN traffic across multiple in-vehicle communication domains without modifying safety-critical ECU behavior. The main requirements are a CAN monitoring interface, sufficient memory to load the quantized Qwen2.5-0.5B backbone, local storage for alerts, and an optimized inference runtime.

During operation, CAN frames are captured passively, transformed into structured token sequences, encoded by the quantized Qwen-based model, and classified through a lightweight prediction head. The framework does not inject, block, or alter CAN messages, which preserves the safety-critical behavior of the vehicle. Although TinyCAN-LLM is more computationally demanding than simple tabular classifiers, 4-bit quantization and LoRA reduce memory and adaptation overhead, making the approach more suitable for gateway-level or edge-assisted deployment than for highly constrained ECUs.

\section{Performance Evaluation and Results}
\label{sec:performance_evaluation}

This section evaluates the proposed TinyCAN-LLM framework on a balanced subset of CICIoV2024. The objective is to assess the effectiveness of the Qwen-based structured sequence modeling approach in terms of training behavior, detection performance, class-level reliability, confidence distribution, alert-oriented explanations, and deployment feasibility.

\subsection{Dataset and Experimental Configuration}
\label{subsec:dataset_config}

The experiments use a balanced 30,000-sample subset of CICIoV2024. The target variable is \texttt{specific\_class}, which contains six classes: \texttt{BENIGN}, \texttt{DoS}, \texttt{GAS}, \texttt{RPM}, \texttt{SPEED}, and \texttt{STEERING\_WHEEL}. The subset contains 5,000 samples per class, providing a balanced setting for evaluating the model across all target classes. The original CAN records are transformed into 7,499 sliding windows before splitting, resulting in 5,099 training windows, 900 validation windows, and 1,500 test windows. Table~\ref{tab:config} summarizes the experimental configuration. TinyCAN-LLM uses Qwen2.5-0.5B as the backbone, 4-bit NF4 quantization, and LoRA adaptation. Only 546,048 parameters are trainable, representing 0.173\% of the total parameters.

\begin{table}[!t]
\caption{Experimental configuration of TinyCAN-LLM.}
\label{tab:config}
\centering
\footnotesize
\begin{tabular}{ll}
\toprule
\textbf{Parameter} & \textbf{Value} \\
\midrule
Dataset & CICIoV2024 subset \\
Samples & 30,000 \\
Classes & 6 \\
Target & \texttt{specific\_class} \\
Window size / stride & 8 / 4 \\
Maximum token length & 256 \\
Backbone & Qwen2.5-0.5B \\
Quantization & 4-bit NF4 \\
LoRA rank / alpha / dropout & 8 / 16 / 0.05 \\
Epochs & 2 \\
Learning rate & $2\times10^{-4}$ \\
Train / validation / test windows & 5,099 / 900 / 1,500 \\
Trainable parameters & 546,048 (0.173\%) \\
\bottomrule
\end{tabular}
\end{table}

\begin{figure}[!t]
    \centering
    \includegraphics[width=\columnwidth]{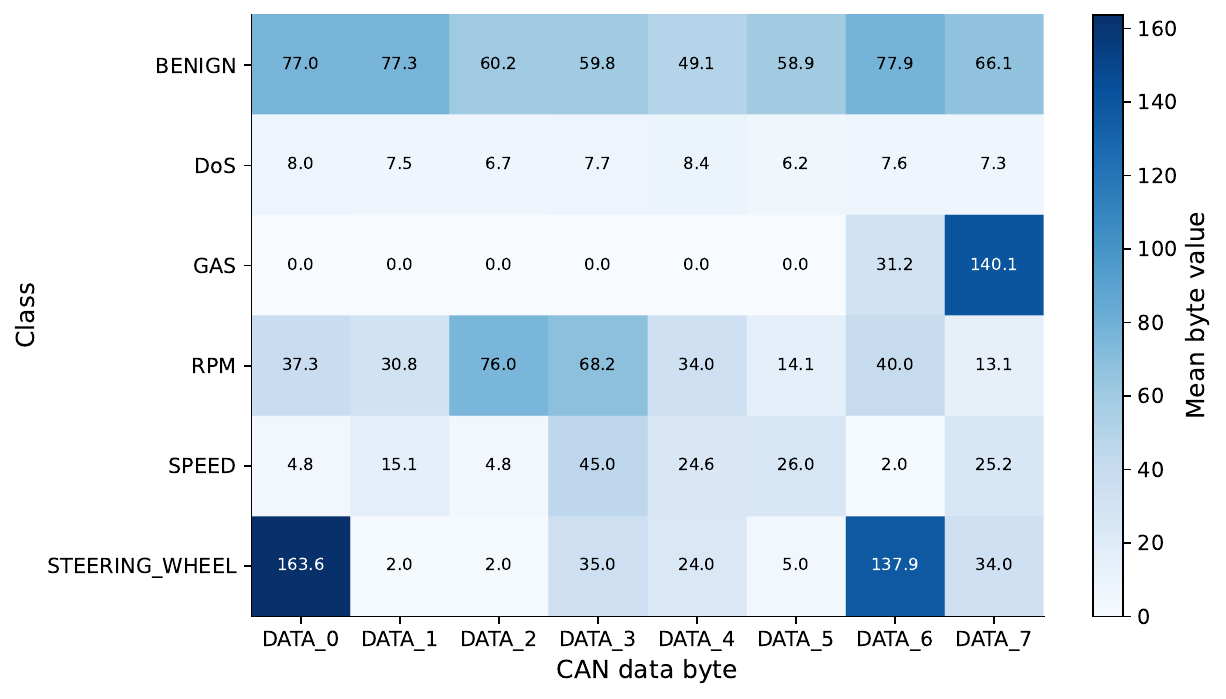}
    \caption{Mean CAN data-byte values for each class in the CICIoV2024 subset.}
    \label{fig:byte_heatmap}
\end{figure}

Fig.~\ref{fig:byte_heatmap} illustrates the mean values of the CAN data bytes for each class. The heatmap shows that the target classes exhibit different byte-level patterns. For example, \texttt{GAS} is mainly associated with a high value in \texttt{DATA\_7}, while \texttt{STEERING\_WHEEL} shows higher values in \texttt{DATA\_0} and \texttt{DATA\_6}. In contrast, the \texttt{DoS} class presents low and relatively uniform byte values, suggesting that some behaviors may be better captured through temporal repetition than through byte magnitude alone. This observation supports the use of sequence-aware CAN representations.

\subsection{Evaluation Metrics and Training Behavior}
\label{subsec:metrics_training}

TinyCAN-LLM is evaluated using metrics that reflect global classification quality, class-level behavior, false alarm tendency, and computational cost. The reported metrics include accuracy, balanced accuracy, class-wise precision, recall, F1-score, macro F1-score, weighted F1-score, macro false positive rate (FPR), training time, and inference latency.

Let $\mathcal{Y}=\{1,\ldots,C\}$ denote the set of target classes and let $N$ be the number of test samples. For each class $c \in \mathcal{Y}$, the one-vs-rest quantities $TP_c$, $FP_c$, $TN_c$, and $FN_c$ denote true positives, false positives, true negatives, and false negatives, respectively. The class-wise precision, recall, false positive rate, and F1-score are defined as
\begin{equation}
    \mathrm{Precision}_c =
    \frac{TP_c}{TP_c+FP_c},
\end{equation}
\begin{equation}
    \mathrm{Recall}_c =
    \frac{TP_c}{TP_c+FN_c},
\end{equation}
\begin{equation}
    \mathrm{FPR}_c =
    \frac{FP_c}{FP_c+TN_c},
\end{equation}
and
\begin{equation}
    \mathrm{F1}_c =
    \frac{2 \cdot \mathrm{Precision}_c \cdot \mathrm{Recall}_c}
    {\mathrm{Precision}_c+\mathrm{Recall}_c}.
\end{equation}
The overall accuracy is computed as
\begin{equation}
    \mathrm{Accuracy} =
    \frac{1}{N}
    \sum_{i=1}^{N}
    \mathbb{I}(\hat{y}_i=y_i),
\end{equation}
where $y_i$ and $\hat{y}_i$ denote the true and predicted labels of the $i$-th sample. Balanced accuracy is computed as the average class-wise recall:
\begin{equation}
    \mathrm{Balanced\ Accuracy} =
    \frac{1}{C}
    \sum_{c=1}^{C}
    \mathrm{Recall}_c.
\end{equation}
The macro F1-score and macro FPR are computed as
\begin{equation}
    \mathrm{Macro\ F1} =
    \frac{1}{C}
    \sum_{c=1}^{C}
    \mathrm{F1}_c,
\end{equation}
and
\begin{equation}
    \mathrm{Macro\ FPR} =
    \frac{1}{C}
    \sum_{c=1}^{C}
    \mathrm{FPR}_c.
\end{equation}
The weighted F1-score accounts for class support:
\begin{equation}
    \mathrm{Weighted\ F1} =
    \sum_{c=1}^{C}
    \frac{n_c}{N}
    \mathrm{F1}_c,
\end{equation}
where $n_c$ is the number of samples belonging to class $c$.

The computational cost is evaluated using the total wall-clock training time and the average inference latency per test window:
\begin{equation}
    \tau_{\mathrm{inf}} =
    \frac{T_{\mathrm{end}}-T_{\mathrm{start}}}{N_{\mathrm{test}}},
\end{equation}
where $N_{\mathrm{test}}$ is the number of test windows.

\begin{figure*}[!t]
    \centering
    \subfloat[Training loss]{
        \includegraphics[width=0.31\textwidth]{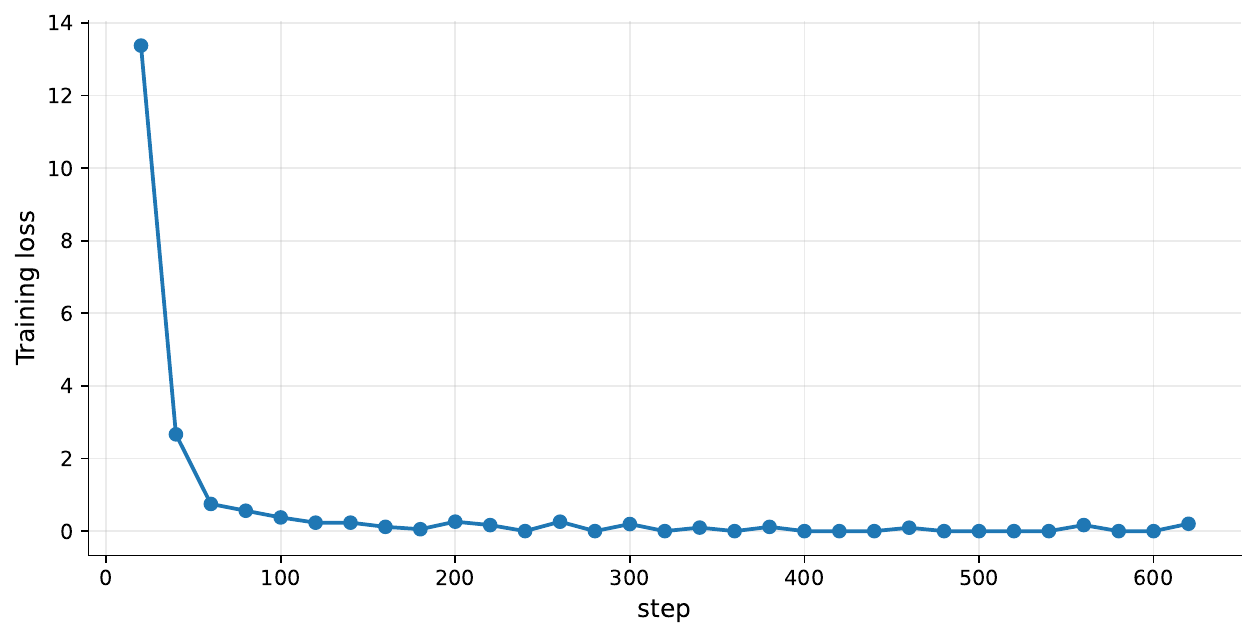}
        \label{fig:training_loss}
    }
    \hfill
    \subfloat[Validation loss]{
        \includegraphics[width=0.31\textwidth]{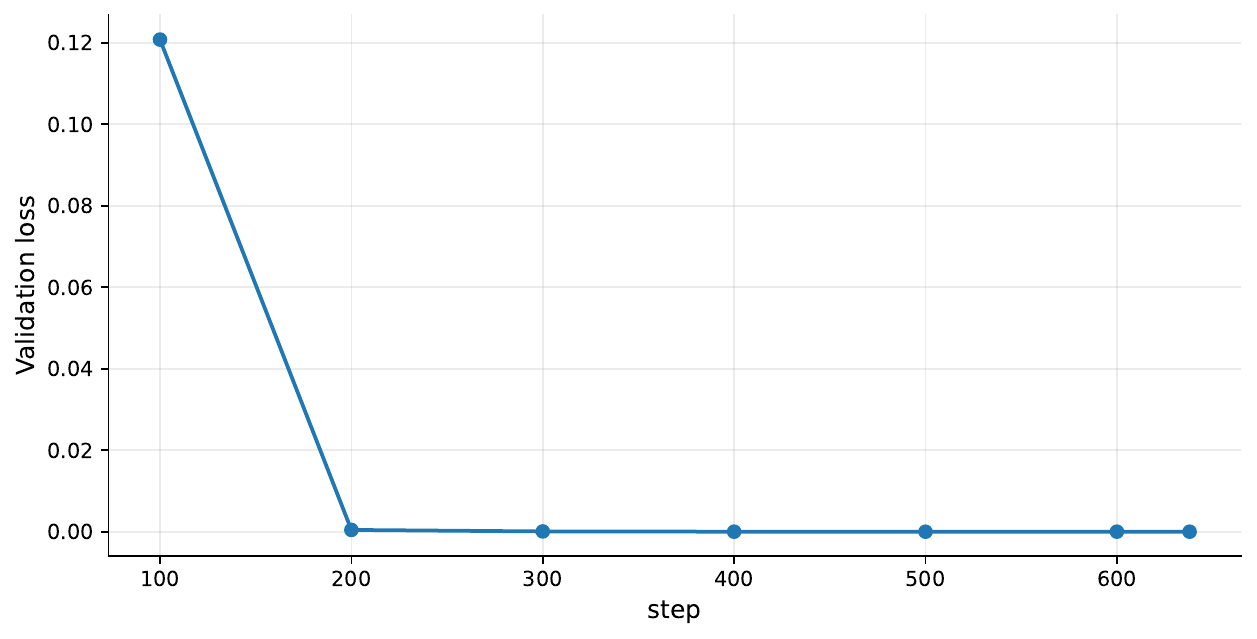}
        \label{fig:eval_loss}
    }
    \hfill
    \subfloat[Validation metrics]{
        \includegraphics[width=0.31\textwidth]{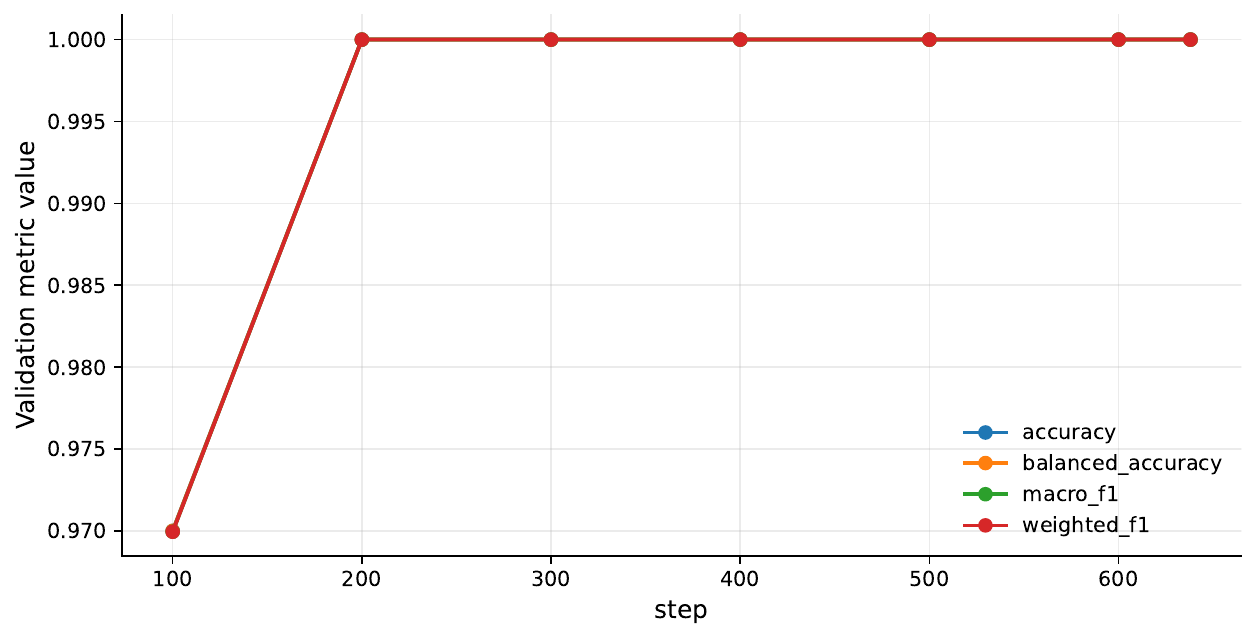}
        \label{fig:validation_metrics}
    }
    \caption{Training behavior of TinyCAN-LLM during fine-tuning.}
    \label{fig:training_behavior}
\end{figure*}

TinyCAN-LLM converges rapidly over two epochs. The total wall-clock training time is 1081.25 s. The recorded training loss decreases from 13.38 to 0.20, while the validation loss decreases to near-zero values during the final evaluation steps. Fig.~\ref{fig:training_behavior} summarizes the training behavior, including the training loss, validation loss, and validation metrics.

\subsection{Detection Performance Analysis}
\label{subsec:detection_results}

Table~\ref{tab:overallresults} summarizes the global performance of TinyCAN-LLM on the test set. The model achieves 99.80\% accuracy, 99.80\% balanced accuracy, 99.80\% macro F1-score, 99.80\% weighted F1-score, and a macro FPR of 0.04\%. The model makes only three errors among 1,500 test windows, while maintaining an average inference latency of 14.3994 ms per window. These results indicate that the proposed structured CAN-token representation, combined with the Qwen-based contextual encoder, can effectively discriminate between the considered CAN traffic classes.

\begin{table}[!t]
\caption{Overall performance of TinyCAN-LLM on the test set.}
\label{tab:overallresults}
\centering
\footnotesize
\begin{tabular}{lc}
\toprule
\textbf{Metric} & \textbf{Value} \\
\midrule
Test windows & 1,500 \\
Correct predictions & 1,497 \\
Accuracy & 0.9980 \\
Balanced accuracy & 0.9980 \\
Macro F1-score & 0.9980 \\
Weighted F1-score & 0.9980 \\
Macro FPR & 0.0004 \\
Inference latency & 14.3994 ms/window \\
Training time & 1081.25 s \\
\bottomrule
\end{tabular}
\end{table}

\begin{figure}[!t]
    \centering
    \includegraphics[width=0.98\linewidth]{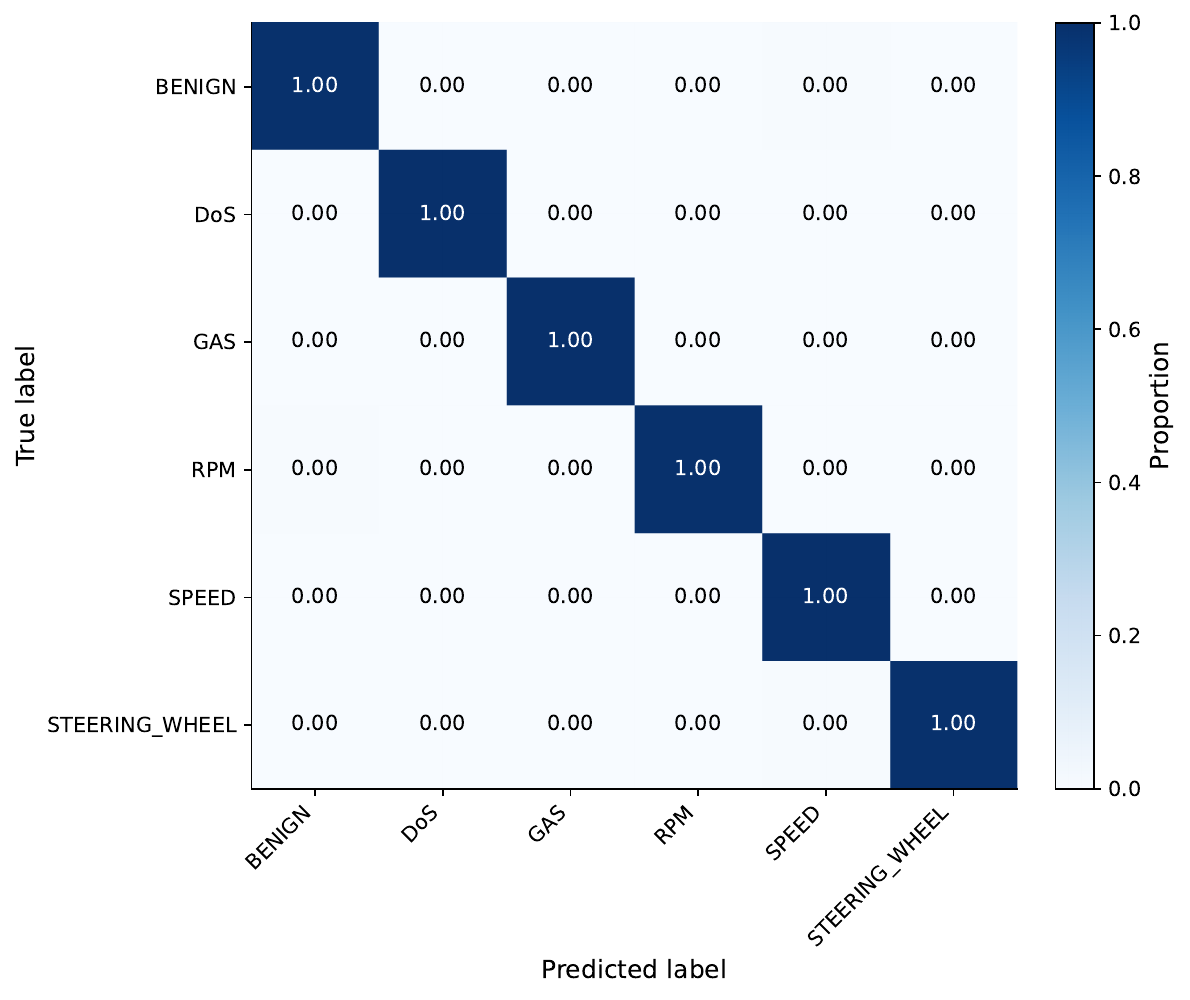}
    \caption{Normalized confusion matrix of TinyCAN-LLM on the test set.}
    \label{fig:confusion}
\end{figure}

\begin{figure}[!t]
    \centering
    \includegraphics[width=0.98\linewidth]{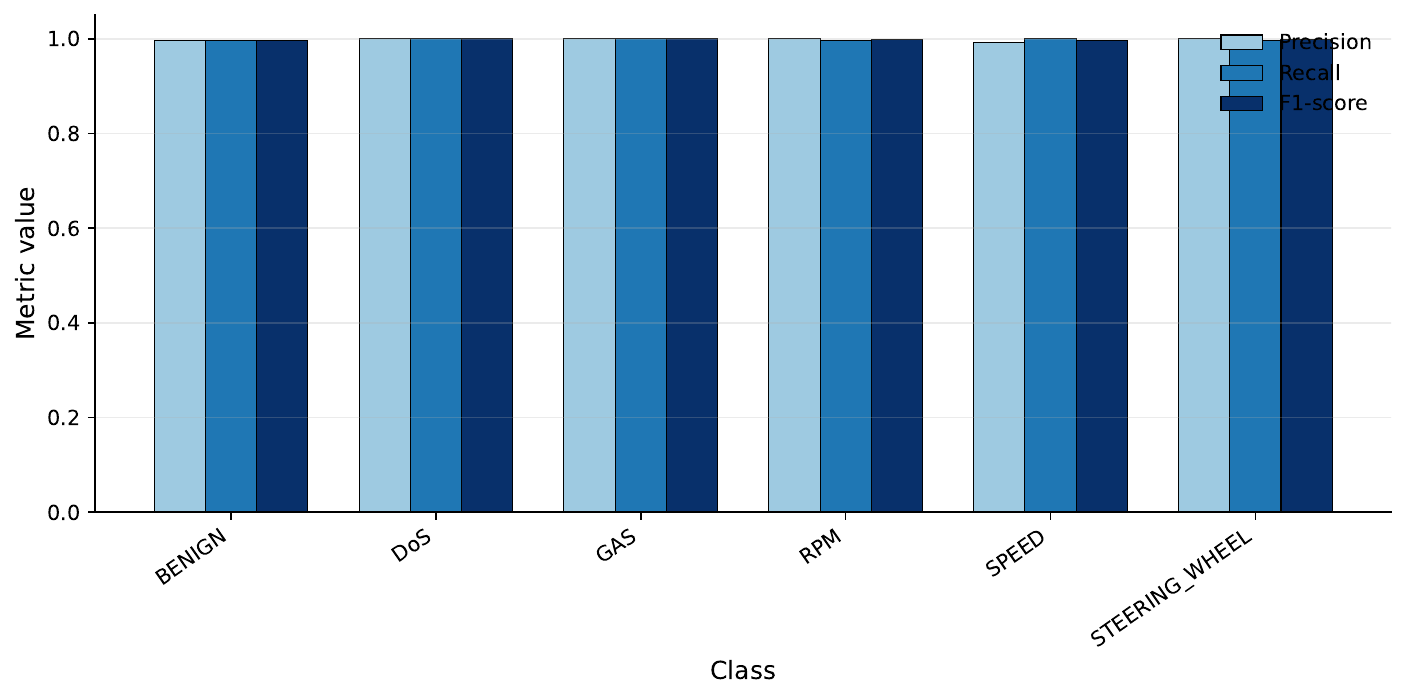}
    \caption{Per-class precision, recall, and F1-score of TinyCAN-LLM.}
    \label{fig:perclassplot}
\end{figure}

Table~\ref{tab:perclass} reports the class-level precision, recall, and F1-score. TinyCAN-LLM perfectly detects the \texttt{DoS} and \texttt{GAS} classes in the test set. The lowest F1-scores are obtained for \texttt{BENIGN} and \texttt{SPEED}, both remaining at 0.9960. The normalized confusion matrix in Fig.~\ref{fig:confusion} confirms that only three misclassifications occur: \texttt{BENIGN} predicted as \texttt{SPEED}, \texttt{RPM} predicted as \texttt{BENIGN}, and \texttt{STEERING\_WHEEL} predicted as \texttt{SPEED}. Fig.~\ref{fig:perclassplot} further summarizes the per-class precision, recall, and F1-score.

\begin{table}[!t]
\caption{Per-class performance of TinyCAN-LLM.}
\label{tab:perclass}
\centering
\scriptsize
\resizebox{\columnwidth}{!}{
\begin{tabular}{lcccc}
\toprule
\textbf{Class} & \textbf{Precision} & \textbf{Recall} & \textbf{F1-score} & \textbf{Support} \\
\midrule
\texttt{BENIGN} & 0.9960 & 0.9960 & 0.9960 & 250 \\
\texttt{DoS} & 1.0000 & 1.0000 & 1.0000 & 250 \\
\texttt{GAS} & 1.0000 & 1.0000 & 1.0000 & 250 \\
\texttt{RPM} & 1.0000 & 0.9960 & 0.9980 & 250 \\
\texttt{SPEED} & 0.9921 & 1.0000 & 0.9960 & 250 \\
\texttt{STEERING\_WHEEL} & 1.0000 & 0.9960 & 0.9980 & 250 \\
\bottomrule
\end{tabular}
}
\end{table}

\subsection{Confidence, Explainability, and Deployment Feasibility}
\label{subsec:confidence_explainability_complexity}

\begin{figure}[!t]
    \centering
    \includegraphics[width=0.98\linewidth]{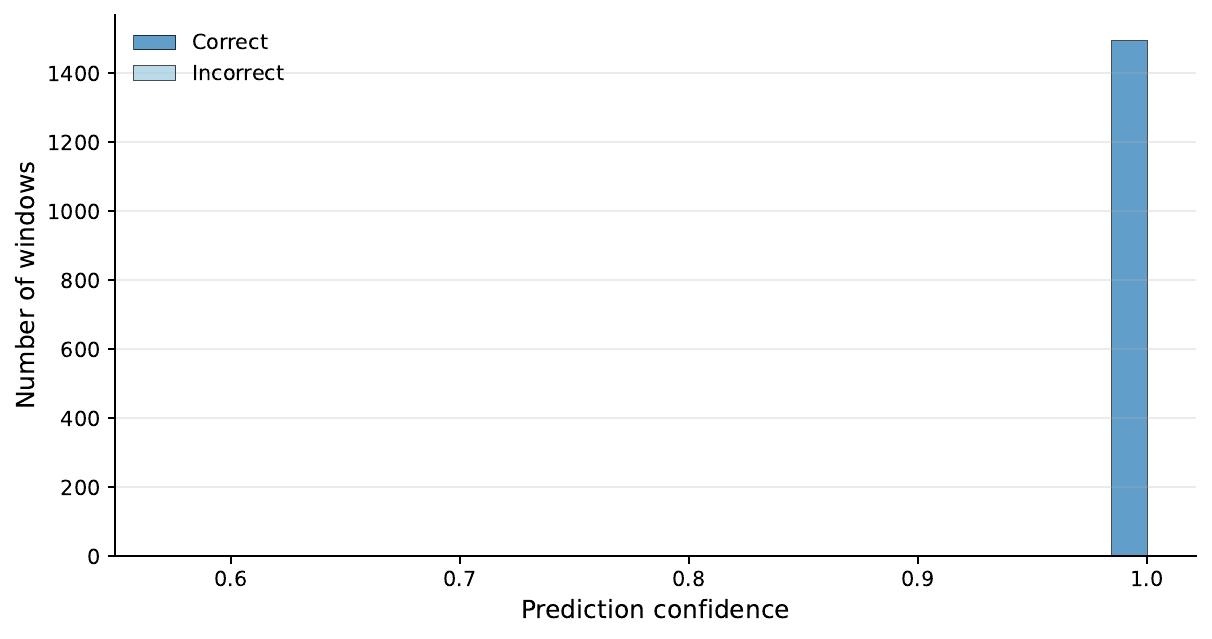}
    \caption{Prediction confidence distribution for correct and incorrect predictions.}
    \label{fig:confidence}
\end{figure}

The prediction confidence is high for most test samples. The mean confidence for correct predictions is 0.9997, while the mean confidence for incorrect predictions is 0.8568. This suggests that confidence can serve as an additional signal for alert prioritization. However, some wrong predictions remain highly confident, indicating that confidence should not be treated as a complete reliability measure on its own. Fig.~\ref{fig:confidence} shows the confidence distribution for correct and incorrect predictions.

Beyond numerical performance, TinyCAN-LLM supports an alert-oriented explanation layer. Since CAN-token sequences are represented in a structured textual form, each prediction can be associated with a concise rationale derived from the predicted class, confidence score, and observed token pattern. This explanation mechanism is not intended to provide formal causal interpretability; rather, it provides operator-friendly alert descriptions that help security analysts understand why a CAN window was flagged. Table~\ref{tab:alert_explanations} reports representative examples of template-based explanations generated for correctly classified windows.

\begin{table*}[!t]
\caption{Representative alert explanations generated by TinyCAN-LLM.}
\label{tab:alert_explanations}
\centering
\footnotesize
\begin{tabular}{p{0.18\textwidth}p{0.74\textwidth}}
\toprule
\textbf{Predicted class} & \textbf{Generated explanation} \\
\midrule
\texttt{BENIGN} &
The CAN sequence is considered benign because its identifier and byte-level pattern are consistent with normal traffic behavior. \\
\midrule
\texttt{DoS} &
The sequence is flagged as DoS because a dominant CAN identifier repeatedly appears within the analyzed window. \\
\midrule
\texttt{RPM} &
The sequence is classified as RPM-related spoofing because the observed byte-level pattern is consistent with class-specific manipulation behavior. \\
\midrule
\texttt{SPEED} &
The sequence is classified as SPEED-related spoofing because the observed token pattern indicates abnormal signal behavior associated with manipulated vehicle data. \\
\midrule
\texttt{STEERING\_WHEEL} &
The sequence is classified as steering-related spoofing because the observed CAN-token pattern reflects class-specific abnormal byte variations. \\
\bottomrule
\end{tabular}
\end{table*}

Since TinyCAN-LLM is fine-tuned offline, the online cost mainly comes from inference on CAN windows. Let $L$ be the token length, $d$ the hidden dimension, and $N_{\ell}$ the number of transformer layers. The dominant inference complexity can be approximated as
\begin{equation}
    \mathcal{O}_{\mathrm{inf}}
    =
    \mathcal{O}
    \left(
    N_{\ell}
    \left(
    L^{2}d + Ld^{2}
    \right)
    \right),
\end{equation}
where $L^{2}d$ corresponds to self-attention and $Ld^{2}$ to projection and feed-forward operations. In this implementation, the maximum token length is bounded to $L=256$, with a CAN window size of $w=8$ and stride $\delta=4$; therefore, the inference cost remains fixed per window and does not grow with the full CAN stream.

The memory footprint is reduced through 4-bit quantization, while LoRA limits the number of trainable parameters to 546,048, corresponding to only 0.173\% of the model parameters. The measured average inference latency is 14.3994 ms per window, which corresponds to
\begin{equation}
    R_{\mathrm{win}} =
    \frac{1}{0.0143994}
    \approx 69.45
    \ \mathrm{windows/s}.
\end{equation}
Since one decision is produced every $\delta=4$ CAN messages, the equivalent processing capacity is approximately
\begin{equation}
    R_{\mathrm{msg}}
    =
    \delta R_{\mathrm{win}}
    \approx 277.8
    \ \mathrm{messages/s}.
\end{equation}
These estimates indicate that TinyCAN-LLM is feasible for gateway-level or edge-assisted CAN monitoring, especially when applied to selected CAN domains, filtered identifiers, or security-relevant message streams. However, it is not intended for highly constrained ECUs.

The results should be interpreted in light of three main limitations. First, the current experiment uses a balanced subset rather than the full CICIoV2024 dataset. Second, repeated CAN messages may inflate performance when random splits are used, even though periodicity is inherent to CAN traffic. Third, final deployment validation requires benchmarking on automotive-grade hardware to measure end-to-end latency, memory usage, energy consumption, and robustness under high-load CAN traffic.

\section{Conclusion}
\label{sec:conclusion}

This paper presented \textit{TinyCAN-LLM}, a lightweight Qwen-based framework for CAN bus intrusion detection in IoV environments. The proposed approach reformulates CAN traffic as structured token sequences by encoding CAN identifiers and data bytes and by using sliding windows to preserve short-term temporal context. A Qwen2.5-0.5B backbone is adapted using 4-bit quantization and LoRA, allowing the model to train only a small fraction of its parameters while learning contextual patterns from consecutive CAN messages. Experimental results on a balanced CICIoV2024 subset show that TinyCAN-LLM achieves 99.80\% accuracy, 99.80\% macro F1-score, and a macro FPR of 0.04\%. The results indicate that CAN traffic can be effectively modeled as a structured symbolic sequence, while the language-model formulation also supports confidence-aware and alert-oriented explanations. Future work will extend the evaluation to the full CICIoV2024 dataset, duplicate-aware validation, leave-attack-out scenarios, additional vehicular datasets, and optimized deployment on automotive edge or in-vehicle gateway platforms.

\section*{Acknowledgment}
This work was supported by the German University of Technology in Oman through the Seed Grant Budget, project number SG2026/NR/CS/AK.

\bibliographystyle{IEEEtran}
\bibliography{ref.bib} 

@inproceedings{korba2023federated,
  title={Federated Learning for Zero-Day Attack Detection in 5G and Beyond V2X Networks},
  author={Korba, Abdelaziz Amara and Boualouache, Abdelwahab and Brik, Bouziane and Rahal, Rabah and Ghamri-Doudane, Yacine and Senouci, Sidi Mohammed},
  booktitle={ICC 2023 - IEEE International Conference on Communications},
  year={2023},
  organization={https://ieeexplore.ieee.org/document/10279368}
}

@article{amara2024zero,
  title={Zero-X: A Blockchain-Enabled Open-Set Federated Learning Framework for Zero-Day Attack Detection in IoV},
  author={Amara korba, Abdelaziz and Boualouache, Abdelwahab and Ghamri-Doudane, Yacine},
  journal={IEEE Transactions on Vehicular Technology},
  year={2024},
  publisher={IEEE}
}

@inproceedings{korba2024life,
  title={A life-long learning intrusion detection system for 6g-enabled iov},
  author={Korba, Abdelaziz Amara and Sebaa, Souad and Mabrouki, Malik and Ghamri-Doudane, Yacine and Benatchba, Karima},
  booktitle={2024 International Wireless Communications and Mobile Computing (IWCMC)},
  pages={1773--1778},
  year={2024},
  organization={IEEE}
}

@inproceedings{diaf2024bartpredict,
  title={Bartpredict: Empowering iot security with llm-driven cyber threat prediction},
  author={Diaf, Alaeddine and Korba, Abdelaziz Amara and Karabadji, Nour Elislem and Ghamri-Doudane, Yacine},
  booktitle={GLOBECOM 2024-2024 IEEE Global Communications Conference},
  pages={1239--1244},
  year={2024},
  organization={IEEE}
}

@article{ciciov2024,
  author  = {Neto, E. C. P. and Taslimasa, H. and Dadkhah, S. and Iqbal, S. and Xiong, P. and Rahman, T. and Ghorbani, A. A.},
  title   = {{CICIoV2024}: Advancing Realistic {IDS} Approaches against {DoS} and Spoofing Attack in {IoV} {CAN} Bus},
  journal = {Internet of Things},
  volume  = {26},
  pages   = {101209},
  year    = {2024}
}

@inproceedings{lora,
  author    = {Hu, Edward J. and others},
  title     = {{LoRA}: Low-Rank Adaptation of Large Language Models},
  booktitle = {Proceedings of the International Conference on Learning Representations},
  year      = {2022}
}

@article{lampe2024can,
  title={Can-train-and-test: A curated CAN dataset for automotive intrusion detection},
  author={Lampe, Brooke and Meng, Weizhi},
  journal={Computers \& Security},
  volume={140},
  pages={103777},
  year={2024},
  publisher={Elsevier}
}

@article{rahal2022antibotv,
  title={Antibotv: A multilevel behaviour-based framework for botnets detection in vehicular networks},
  author={Rahal, Rabah and Amara Korba, Abdelaziz and Ghoualmi-Zine, Nacira and Challal, Yacine and Ghamri-Doudane, Mohamed Yacine},
  journal={Journal of Network and Systems Management},
  volume={30},
  number={1},
  pages={15},
  year={2022},
  publisher={Springer US New York}
}

@article{rajapaksha2023ai,
  title={Ai-based intrusion detection systems for in-vehicle networks: A survey},
  author={Rajapaksha, Sampath and Kalutarage, Harsha and Al-Kadri, M Omar and Petrovski, Andrei and Madzudzo, Garikayi and Cheah, Madeline},
  journal={ACM Computing Surveys},
  volume={55},
  number={11},
  pages={1--40},
  year={2023},
  publisher={ACM New York, NY}
}

@article{korba2025mitigating,
  title={Mitigating iot botnet attacks: An early-stage explainable network-based anomaly detection approach},
  author={Korba, Abdelaziz Amara and Diaf, Alaeddine and Bouchiha, Mouhamed Amine and Ghamri-Doudane, Yacine},
  journal={Computer Communications},
  pages={108270},
  year={2025},
  publisher={Elsevier}
}

@inproceedings{al2026user,
  title={User-Centric Phishing Detection: A RAG and LLM-Based Approach},
  author={Al Barwani, Abrar Hamed and Korba, Abdelaziz Amara and Anwar, Raja Waseem},
  booktitle={2026 IEEE International Conference on Consumer Electronics (ICCE)},
  pages={1--6},
  year={2026},
  organization={IEEE}
}

@article{al2026llm,
  title={LLM-assisted end-to-end binary decompilation: a hierarchical generation and semantic reconstruction approach},
  author={Al-Ruqaishi, Yousuf and Amara Korba, Abdelaziz and Al Khanjari, Sharifa},
  journal={The Journal of Supercomputing},
  volume={82},
  number={6},
  pages={356},
  year={2026},
  publisher={Springer}
}

@article{tellache2025advancing,
  title={Advancing autonomous incident response: Leveraging LLMs and cyber threat intelligence},
  author={Tellache, Amine and Korba, Abdelaziz Amara and Mokhtari, Amdjed and Moldovan, Horea and Ghamri-Doudane, Yacine},
  journal={arXiv preprint arXiv:2508.10677},
  year={2025}
}

@article{ma2022gru,
  title={A GRU-Based Lightweight System for CAN Intrusion Detection in Real Time},
  author={Ma, Haoyu and Cao, Jianqiu and Mi, Bo and Huang, Darong and Liu, Yang and Li, Shaoqian},
  journal={Security and Communication Networks},
  volume={2022},
  number={1},
  pages={5827056},
  year={2022},
  publisher={Wiley Online Library}
}

@ARTICLE{9216166,
  author={Hossain, Md Delwar and Inoue, Hiroyuki and Ochiai, Hideya and Fall, Doudou and Kadobayashi, Youki},
  journal={IEEE Access}, 
  title={LSTM-Based Intrusion Detection System for In-Vehicle Can Bus Communications}, 
  year={2020},
  volume={8},
  number={},
  pages={185489-185502},
  doi={10.1109/ACCESS.2020.3029307}}

@ARTICLE{10105249,
  author={Park, Sung Bum and Jo, Hyo Jin and Lee, Dong Hoon},
  journal={IEEE Access}, 
  title={G-IDCS: Graph-Based Intrusion Detection and Classification System for CAN Protocol}, 
  year={2023},
  volume={11},
  number={},
  pages={39213-39227},
  doi={10.1109/ACCESS.2023.3268519}}

@inproceedings{quintano2025pa,
  title={PA-JJAMA: An LLM Based Intrusion Detection System for CAN Bus Networks},
  author={Quintano, Joshua and Qiang, Yao and Fu, Huirong},
  booktitle={2025 IEEE 22nd International Conference on Mobile Ad-Hoc and Smart Systems (MASS)},
  pages={682--687},
  year={2025},
  organization={IEEE}}

@inproceedings{diaf2024beyond,
  title={Beyond detection: Leveraging large language models for cyber attack prediction in iot networks},
  author={Diaf, Alaeddine and Amara Korba, Abdelaziz  and Karabadji, Nour Elislem and Ghamri-Doudane, Yacine},
  booktitle={2024 20th International Conference on Distributed Computing in Smart Systems and the Internet of Things (DCOSS-IoT)},
  pages={117--123},
  year={2024},
  organization={IEEE}
}

\end{document}